\documentclass{article}

\usepackage{PRIMEarxiv}

\usepackage[utf8]{inputenc} 
\usepackage[T1]{fontenc}    
\usepackage{hyperref}       
\usepackage{url}            
\usepackage{booktabs}       
\usepackage{amsfonts}       
\usepackage{nicefrac}       
\usepackage{microtype}      
\usepackage{lipsum}
\usepackage{fancyhdr}       
\usepackage{graphicx}       
\graphicspath{{media/}}     
\usepackage{enumerate}

\title{Temporal Awareness as a Theoretical and Empirical Framework for Understanding Human-Autonomy Interactions
\thanks{\textit{\underline{Citation}}: 
Rantanen, E. M. (2027). Temporal Awareness as a Theoretical and Empirical Framework for Understanding Human-Autonomy Interactions. Presented at \textit{The Annual ACM Conference on Intelligent User Interfaces Mental Models in AI Workshop}, February, 2027, in Helsinki, Finland} 
}

\author{
  Esa M. Rantanen\\
  Rochester Institute of Technology \\
  Rochester, NY, USA \\
  \texttt{esa.rantanen@rit.edu} \\
}

\begin{document}
\maketitle

\begin{abstract}
This paper aims to address the challenge of concurrently measuring human performance in interaction with dynamic systems of varying degrees of automation by reviewing techniques for deriving meaningful performance measures from both system and human data outputs. Data requirements for these measures, assessment of their validity in representing human factors such as  task load, situation awareness, and task performance, and the validity and utility of these measures are presented in a review of several laboratory experiments as well as analyses of simulation data. In addition to measuring human performance in control of dynamic system, an extended goal is to provide means for both assessment and development of human-autonomy teaming with increasingly capable machine learning and artificial intelligence applications.
\end{abstract}


\section{Introduction}

A construct is an idea or theory containing various conceptual elements, typically one considered to be subjective and not based on empirical evidence. Mental model is a such a construct, first coined  by Kenneth Craik in 1967 [1] and promoted by Philip Johnson-Laird [2] and others [3, 4]. Despite its vagueness, mental model as a construct is intuitive, able to consolidate much psychological theorizing, and useful in describing human interactions with systems [5]. Situation awareness (SA) [6, 7] is a construct closely related to mental models, but with a clear distinction: mental models is considered a static construct, whereas SA is a current instantiation of mental models [8]. 

Human operation and control of almost any device or system depends on at least some internal representation of the system, providing an explanation of its functioning and predictions of it future states and consequences of the operator's inputs to it. The increasing reliance on automation in control of dynamic systems across various industries---from aviation [9] and healthcare [10] to manufacturing [11] and military operations [12]---has underscored the need for a deeper understanding of how humans interact with such systems. As the degree of automation in these systems rises, so too does the complexity of the human-system interaction (HSI), presenting unique challenges in evaluating human performance [13]. These interactions are no longer confined to simple task execution but involve adaptive, often real-time, decision-making, where human operators must respond to evolving system states, manage automated processes, and maintain good SA.

To optimize these systems and improve performance outcomes, it is essential to develop robust methodologies that accurately measure the effectiveness of human performance in dynamic environments. Traditional human performance metrics, which focus on static or linear tasks [14, 15] may not fully capture the complexities of modern, automated systems. Consequently, there is a growing need to refine these metrics to account for concurrent system and human outputs [13, 15], as well as to incorporate more sophisticated data analysis techniques to better understand underlying human factors [14]. These insights presented here will be particularly valuable for improving system design, operator training, and performance assessment in high-stakes domains where HSI plays a critical role.

\section{Temporal Awareness}

Time is an inherent component and constraint in nearly every human activity as well as integral dimension of mental models. Anticipation of changes---in time---of systems' states and correct timing of corresponding actions is essential in control of dynamic systems. Time provides therefore for overt access to covert mental models. Timing data (e.g., reaction times) are relatively easy to obtain under both experimental and naturalistic conditions, and time is a variable that is common to the human, the task, and the environment, making time a common unit of measurement of human performance in the context of the task. Timing data may be used to infer the ``goodness'' of the temporal dimension of the operator’s mental model of the task or the system being controlled [16]. Temporal awareness may be understood as a hypothetical cognitive construct and a special case of SA, commonly defined on three levels as ``perception of elements in the environment within a volume of time and space (1), the comprehension of their meaning (2), and the projection of their status in the near future (3)'' [17]. Temporal awareness is thus particularly relevant to Level 3 SA. 

Much psychological and engineering research (e.g., tracking studies) have a long history investigating human performance in controlling dynamic systems, but time as an explicit focus in human performance studies has only recently gained in importance. Research of operator performance in process control clearly show that operators do not merely react to information presented to them on panels and meters, but act on the basis of their understanding of the context of the information and the specific task they are performing [18].  

\subsection{Human Factors of Temporal Awareness}

The difficulties humans have in the control of dynamic situations and systems are also well documented [19, 20] as are the sometimes catastrophic consequences of these complications in many high-risk sectors [21].  Examples of such occurrences include air traffic controllers who ``lose the picture'' of the traffic under their responsibility, pilots who ``fall behind'' their aircraft, and control room operators who become overwhelmed by unanticipated events and fall into a reactive mode of operation.  

Many operator errors can be classified as temporal [22].  Consequently, there are several examples of the benefits of computer aiding in predicting the future states of the system in air traffic control (ATC) [23, 24], process control [25], and aircraft cockpits [26].

Task prioritization is critical to good human performance and presumes awareness of temporal task characteristics and constraints, which may be hypothesized to be a function of two parallel processes: (1) Some internal timekeeping mechanism, and (2) the attentional and perceptual processes that sample the external environment [27]. We may further hypothesize that human sampling behavior depends on three distinct aspects of temporal awareness: (1) estimation of time to act on a task or update temporal awareness from cues available in the environment, (2) awareness of the time available for action or checking of cues, and (3) awareness of the time required to perform action or check cues. Temporal awareness might also contain ``quality'' information; for example, a suspicion that the internal model cannot be trusted would prompt a person to seek to check or update it by looking up some external cues (e.g., check relative positions of aircraft on a plan view display). 

Task prioritization in dynamic task environments is also the operators’ primary task load management tool, driven by ``awareness of time available to perform tasks, anticipation of future difficulties, and the [operator’s] knowledge of his or her capacity'' [28]. Anticipation of future difficulties, and the operators’ knowledge of their capacity can be expressed in terms of time, as time required to perform a task. Effective time management and task prioritization depend on good Level 3 SA [7]. 

One of the primary drivers of mental workload is time pressure [29, 30, 31, 32]. Time pressure can be defined as the ratio of time available to time required to perform a task [29, 30], or an aggregation of such measures over a given performance period. Human performance can also be measured in terms of time, for example, as temporal errors (too early, too late, out of sequence, etc.) [18, 22], The Contextual Control Model (COCOM) identifies four control modes along the continuum of perceived time available and degree of control: (1) strategic, (2) tactical, (3) opportunistic, and (4) scrambled, where strategic and tactical may be considered \emph{proactive} and opportunistic and scrambled \emph{reactive} performance [33].

\subsection{Cognitive Demands of Temporal Awareness}

There are many specific demands temporal awareness places on human cognitive system and -processes. Time perception would seem to be a key to temporal awareness. Time, however, is not directly perceptible but only indirectly, through some time-keeping devices (e.g., clocks) and motion (e.g., on displays). Temporal cognition involves further processing of indirect cues of time available in the operational environment.

Monitoring of tasks and temporal cues to them, and estimation opening and closing of windows or opportunity and time available to perform tasks imposes attentional demands on the operator. Maintenance of a mental ``laundry-'' or ``to-do'' list and task prioritization loads working- and prospective memory. Knowledge of time required to perform tasks requires a (static) mental model of task requirements and own performance, which presumably reside in long-term memory. Estimation of elapsed time during tasks and distractions assumes some kind of a ``mental clock'' or some other, internal, time-keeping mechanism. 

Given the high cognitive demands, most operators are unlikely to be able to maintain perfect temporal awareness. This raises important research questions: (1) What are the consequences of imperfect temporal awareness? Temporal awareness means a difference between proactive and reactive behavior, or strategic, tactical, opportunistic, and scrambled control modes [33]. (2) What temporal cues do operators use to sequence and prioritize their tasks? This question pertains to design of displays---using all sensory modalities---to provide operators cues about temporal aspects of their tasks.

\section{Empirical Considerations}

Measuring the goodness of covert temporal awareness (i.e., accurate mental models of temporal aspects of tasks at hand), which presumably underlies human performance in interactions with dynamic systems, is a three-part problem: (1) What data (system events) may be recorded from both the system humans interact with, and what data (observable human actions) may be recorded from the human in response to, or in anticipation of, system events;  (2) how can human interactions with the system be modeled based on the available data (system events and human actions) and human performance as an operator of the system measured; and (3) how can the validity of these models and measures as representative of covert mental models and temporal awareness be ascertained?

Any ``whole'' task, performance of which is of primary interest, always consists of multiple subtasks, and it is the performance in these subtasks that determine the overall task performance. This is quite easy to grasp considering any everyday task; even making coffee on a coffee maker requires a sequence of steps, which need to be performed correctly (measuring and grinding coffee and measuring water) and in correct order to make coffee. Errors in subtasks (forgetting to put ground coffee  or water in the coffee maker) would result in failure to make coffee or even damage to the coffee maker.

In more complex task environments the hierarchy of subtasks, both in time and in importance, may also vary dynamically. Some tasks may have immediate importance where failure to perform them or errors in their performance may be manifested immediately. Other subtasks may be postponed, albeit not infinitely; the cumulative effect of neglected subtasks will eventually affect whole task performance (again, everyday examples abound). Task priority may be determined from the ``outside'', at the outset. For example, in flying an airplane, every pilot is taught never to deviate from the hierarchy of ``aviate, navigate, communicate''. In other situations and under heavy workload, task shedding may be appropriate to safeguard overall task performance. Here, the challenge is to dynamically monitor the overall system status and judge subtask performance (e.g., task shedding) relative to that.

\subsection{Measuring Temporal Awareness}

Relevant variables may be derived from tasks and human performance as they fold in time. Figure~\ref{variables} illustrates these concepts:

\begin{figure}[h]
  \centering
 \includegraphics[width=3in]{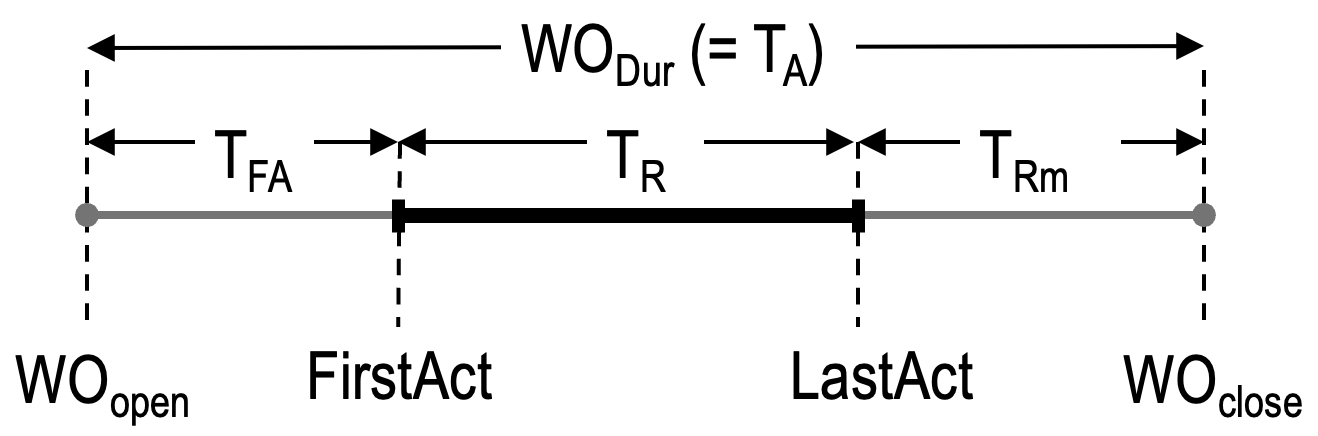}
  \caption{Derivation of temporal variables from task dynamics; from [16, 34]}
  \label{variables}
\end{figure}

The most important variable, on which the subsequent variables depend on, is a window of opportunity ($WO$). It is defined as the elapsed time from the earliest time a required action in response to some system demand may be taken, the opening of the $WO$ ($WO_{Open}$), to the time by which the action must be completed, or closing of the $WO$ ($WO_{Close})$. The duration of the $WO$ ($WO_{Dur}$) is also the time available ($T_A$) to perform the action:

\begin{equation}
  T_A=WO_{Close}-WO_{Open}
\end{equation}

Time required ($T_R$) is the elapsed time from the beginning of the action on a task to its completion. The ratio of $T_R$ to $T_A$ is time pressure ($TP$), another critical temporal variable affecting both temporal awareness and task performance:

\begin{equation}
  TP=\frac{T_R}{T_A}
\end{equation}

Clearly, as long as $TP<1$ the task is possible to perform within its $WO$. This ratio may be used in task analysis or as an independent variable in experimental designs to quantify $TP$ imposed on the operator. Given the importance of $T_P$ on operator's mental workload [30] task load ($TL$), or the objective demands of the tasks on the operator, may be defined in similar terms; note that in this equation $WO$ and $T_A$ have been used interchangeably [16]:

\begin{equation}
  TL=\frac{n\sum\limits_{i=1}^{n}T_{R_i}}{\sum\limits_{j=1}^{m} WO_j}
\end{equation}

To infer operator temporal awareness, several additional variable may be derived. The time to first action ($T_{FA}$) is the time elapsed from opening of the window to the first action in the corresponding task, or

\begin{equation}
    T_{FA}=FirstAct-WO_{Open}
\end{equation}

Presumably, proactive operators with good temporal awareness are able to anticipate opening of the $WO$ and will act on the tasks promptly, exhibiting small $T_{FA}$ values and small variability in $T_{FA}$. Conversely, reactive performance is signified by large variability in $T_{FA}$ [16]. 

A related measure is the time remaining within the window of opportunity at the completion of the required action on a task ($T_{Rm}$):

\begin{equation}
    T_{Rm}=WO_{Close}-LastAct
\end{equation}

Clearly, a negative $T_{Rm}$ value indicates that the operator was late completing the task, with consequences dependent on the criticality of the task.

Other temporal measures derived from operator performance data are the temporal response index ($TRI$) and time-since-last-interaction ($TSLI$). $TRI$ is defined as the ratio between $T_{FA}$ and $WO_{Dur}$ or the proportion of available time consumed before engaging in a task. Low TRI values indicate earlier task initiation relative to its WO, and high $TRI$ values indicate delayed action and potentially a reduction in flexibility to handle future task demands. $TRI$ also normalizes the $T_{FA}$ relative to the total time available for task completion, allowing comparison between tasks of differing temporal constraints. $TSLI$ is defined as the duration between the most recent system interaction and the arrival of the current task ($WO_{Open}$) and it captures temporal relationships between system interactions and demands representing how recently attention was focused elsewhere in the environment [35].

\subsection{Empirical Findings}

Several experiments and analyses of operational data provide support for the validity of the measures of temporal awareness described above. Taskload manipulation by temporal variables in an abstract multi-task experiment clearly demonstrated the effect of $TP$ on performance, as well as the sensitivity of temporal performance measures [36], replicating previous results [37]. 

A subsequent experiment using both the aforementioned abstract multi-task as well as a similar (i.e., 4-task) setting with air traffic control (ATC) separation problems demonstrated performance decrement in terms of $T_{FA}$ distributions as temporal $TL$ was manipulated: The means and variances of $T_{FA}$ distributions increased as $TL$ increased, also increasing the probability of completing the tasks after closing of the $WO$ (i.e., the tails of the distributions extending past $WO_{Close}$) [16].

Analysis of data from high-fidelity ATC simulations with professional controllers as participants allowed for identification of several relevant tasks:  (1) Receive handoffs, (2) respond to aircraft radio calls, (3) descend arriving traffic to predetermined coordination altitude, (4) resolve conflicts, (5) system data entry, (6) initiate handoffs, and (7) transfer communications.
For each of the above tasks, the following temporal variables were computed: $WO_{Open}$ and $WO_{Close}$ (and $WO_{Dur}$), $T_R$, $T_{FA}$, and $T_{Rm}$. Both mean and variance of $T_{FA}$ generally increased as a function of increased traffic load, indicating later responses to tasks as they arose and less consistent timing of actions, as well as diminishing margins of error for too late responses, suggesting decreasing temporal awareness under higher traffic loads and reactive behavior. However, controllers seemed aware of the temporal characteristics of their tasks as they performed tasks that had been ``available'' longer, that is, whose WO had opened earlier, before tasks whose $WO$ had been opened later, signifying a ``first come, first served'' heuristic [34].

The temporal measures reviewed here have also been shown to be sensitive to changes in performance in response to changes in task demands. In similar experimental task as in [16, 36] participants showed improvement in their temporal performance, measured by the distributions of $T_{FA}$, as they got used to a repeating pattern in the temporal demands of the task, as well as a momentary degradation in temporal performance when task demands changed during the experiment [38].

Two recent experiments offer further evidence of the critical role of temporal awareness in interactions with dynamic tasks and validate the measures of temporal awareness. In yet another experiment using the abstract 4-task paradigm [16, 36, 38] manipulation of task complexity was effective in increasing the observed $T_R$ and consequently $TP$, decreasing $T_{Rm}$ between easy and hard conditions. Relative time pressure was also associated with prioritization decisions, participants predominately selecting the highest $TP$ task available [35].

Analysis of data from an experiment using a modified NASA Multi-Attribute Task Battery (MATB)-II task [39] showed that distinct behavioral patterns associated with different temporal constraints could be recovered from objective data. The model, constructed using two temporal measures theorized to reflect covert temporal awareness, $TSLI$ and the $TRI$, recovered behavioral patterns associated with nontrivial differences in participants' task performance. These findings highlight the importance of temporal cognition in human performance and provide means for objective human (and system) performance monitoring in complex, dynamic task environments [40]. 

\section{Human-Autonomy Teaming}

With applications of automation becoming both more ubiquitous and capable, a new term describing human automation interactions (HAI) has become necessary. Human-autonomy teaming (HAT) refers to humans and intelligent, autonomous agents working \emph{inter}dependently toward a common goal [41, 42]. In HAT, the presumption is that the automation is \emph{agentic}, that is, capable of actions independent of human input or supervision. In the taxonomy by Sheridan and Verplank [43], agentic automation would be on level 6 or above (level 6 allows the human a restricted time to veto before automatic execution).

The HAT problem may be approached from the cognitive systems engineering (CSE) perspective, where the basic unit of analysis is joint cognitive systems (JCS). JCS treats collections of people and technologies holistically, as a single unified entity capable of performing cognitive work, going beyond CSE, which is applied to design of systems to support human cognition. This is particularly important in complex, high-risk, operational environments, where agentic AI innovations are most likely to be implemented and where HAT is presumably the predominant operational mode.

The history of CSE may be traced back to the accident at the Three Mile Island nuclear power plant (NPP) near Harrisburg, PA, in 1979 [44]. CSE was established as a distinct subfield of both engineering and human factors by Jens Rasmussen [45, 46] and Erik Hollnagel [33, 47] in Europe and David Woods in the U.S. [25, 48]. The intellectual roots of CSE reach even further back, to cognitive psychology, systems theory [49, 50], ecological psychology [51, 52], and  distributed- [53] and situated cognition [54].

Temporal awareness, which combines both systems functioning and human interactions with them in a single framework, by merging systems and human data to measure a match between them along a common variable, that is, temporal awareness of human operators of systems' dynamics, offers an attractive path to examine JCS. There are, however, some significant challenges for future research.

As can be seen in the above review, measurement of temporal awareness is dependent on identification of distinct tasks in objective data and, furthermore, identification of the key temporal variables within the tasks (e.g., $WO$, $FirstAct$, and $LastAct$), from which further measures may be derived. A particular research question is that of sampling. As the human operator samples temporal cues from the system (an important research question in its own right), what sample of human-system interactions would suffice to provide a comprehensive and adequately accurate picture of the human temporal awareness?

Timely analyses of these data pose further challenges. The goal of this research program is to monitor human temporal awareness concurrently with task performance, so that any lapses in human performance may be detected and compensated by autonomous agents for seamless HAT. The latter notion raises one more, very important, research question: If the measures described here provide for valid proxies of covert human cognitive states (i.e., temporal awareness), what about the system's (e.g., agentic AI) awareness of the human in HAT settings? The goal of future research is to both measure and to provide means for mutual awareness in HAT.

\section*{Acknowledgments}
The research reported here were supported in part by the National Science Foundation under Award No. DGE-2125362. Any opinions, findings, and conclusions or recommendations expressed in this paper are those of the authors and do not necessarily reflect the views of the National Science Foundation. 

\section*{Ethics and Privacy Statement}

All research by the author cited here had been reviewed and approved by the author's universities' Internal Review  Boards (IRBs)

\section*{References}

\begin{enumerate}[ {[}1{]} ]
\item Kenneth James Williams Craik. The nature of explanation, volume 445. \textit{CUP Archive}, 1967.
\item Philip Nicholas Johnson-Laird. \textit{Mental models: Towards a cognitive science of language, inference, and consciousness}. Number 6. Harvard University Press, 1983.
\item William B Rouse. \textit{Systems engineering models of human-machine interaction}. North Holland, New York, 1980.
\item Donald A Norman. Some observations on mental models. In \textit{Mental models}, pp. 7–14. Psychology Press, 2014.
\item Jens Rasmussen. Mental models and the control of actions in complex environments. \textit{Risø-M No. 2656}, 1987.
\item Mica R Endsley. \textit{Situation awareness in dynamic human decision making: Theory and measurement}. PhD thesis, University of Southern California, Los Angeles, CA, 1990.
\item Mica R Endsley. Measurement of situation awareness in dynamic systems. \textit{Human Factors, 37}(1):65–84, 1995.
\item Mica R Endsley. Situation awareness misconceptions and misunderstandings. \textit{Journal of Cognitive Engineering and Decision making, 9}(1):4–32, 2015.
\item Charles E Billings. \textit{Aviation automation: The search for a human-centered approach}. CRC Press, 2018.
\item Pasquale Pace, Gianluca Aloi, Raffaele Gravina, Giuseppe Caliciuri, Giancarlo Fortino, and Antonio Liotta. An edge-based architecture to support efficient applications for healthcare industry 4.0. \textit{IEEE Transactions on Industrial Informatics, 15}(1):481–489, 2018.
\item Mohd Javaid, Abid Haleem, Ravi Pratap Singh, and Rajiv Suman. Enabling flexible manufacturing system (fms) through the applications of industry 4.0 technologies. \textit{Internet of Things and Cyber-Physical Systems, 2}:49–62, 2022.
\item Ajey Lele and Ajey Lele. \textit{Industry 4.0. Disruptive Technologies for the Militaries and Security}, pp. 205–215, 2019.
\item Wei Xu, Marvin J Dainoff, Liezhong Ge, and Zaifeng Gao. Transitioning to human interaction with ai systems: New challenges and opportunities for HCI professionals to enable human-centered AI. \textit{International Journal of Human–Computer Interaction, 39}(3):494–518, 2023.
\item Praveen Damacharla, Ahmad Y Javaid, Jennie J Gallimore, and Vijay K Devabhaktuni. Common metrics to benchmark human-machine teams (hmt): A review. \textit{IEEE Access, 6}:38637–38655, 2018.
\item Waldemar Karwowski. A review of human factors challenges of complex adaptive systems: discovering and understanding chaos in human performance. \textit{Human Factors, 54}(6):983–995, 2012.
\item Esa M Rantanen and Brian R Levinthal. Time-based modeling of human performance. \textit{Proceedings of the Human Factors and Ergonomics Society Annual Meeting, 49}(12):1200–1204, 2005.
\item Mica R. Endsley. \textit{SAGAT: A methodology for the measurement of situation awareness}. Technical Report NOR DOC 87-83, Northrop Corp., Hawthorne, CA, 1988.
\item Erik Hollnagel. Plan recognition in modelling of users. \textit{Reliability Engineering \& System Safety, 22}(1-4):129–136,
1988.
\item William A Wagenaar and Sabato D Sagaria. Misperception of exponential growth. \textit{Perception \& Psychophysics, 18}:416–422, 1975.
\item Christopher D Wickens, William S Helton, Justin G Hollands, and Simon Banbury. \textit{Engineering Psychology and Human Performance}. Routledge, 2021.
\item Veronique de Keyser. Time in ergonomics research. \textit{Ergonomics, 38}(8):1639–1660, 1995.
\item Françoise Decortis, Véronique de Keyser, Pietro Carlo Cacciabue, and Giuseppe Volta. The temporal dimension of man-machine interaction. In \textit{Human-Computer Interaction and Complex Systems}. San Diego, CA: Academic Press Inc., 1991.
\item James P McGee, Anne S Mavor, and Christopher D Wickens. \textit{Flight to the future: Human factors in air traffic control}. National Academies Press, 1997.
\item James P McGee, Raja Parasuraman, Anne S Mavor, and Christopher D Wickens. \textit{The future of air traffic control: Human operators and automation}. National Academies Press, 1998.
\item David D Woods and Emilie M Roth. Cognitive systems engineering. In \textit{Handbook of Human-Computer Interaction}, pp. 3–43. Elsevier, 1988.
\item Earl L Wiener and Renwick E Curry. Flight-deck automation: Promises and problems. \textit{Ergonomics, 23}(10):995–1011, 1980.
\item Ulric Neisser. \textit{Cognition and Reality}. San Francisco, 1976. Dt.: \textit{Kognition und Wirklichkeit. Prinzipien und Implikationen einer kognitiven Psychologie}, Stuttgart, 1979.
\item Shayne Loft, Penelope Sanderson, A Neal, and M Mooij. Predicting mental workload in en route air traffic control: Critical review and broader implications. \textit{Human Factors, 49}(3):373–399.
\item Keith C Hendy. Situation awareness and workload: Birds of a feather? In \textit{Situation Awareness: Limitations and Enhancement in the Aviation Environment}, pp. 197–203, April 1995.
\item Keith C Hendy, Jianqiao Liao, and Paul Milgram. Combining time and intensity effects in assessing operator information-processing load. \textit{Human Factors, 39}(1):30–47, 1997.
\item Peter A Hancock and Mark H Chignell. Mental workload dynamics in adaptive interface design. \textit{IEEE transactions on Systems, Man, and Cybernetics, 18}(4):647–658, 2002.
\item Irene V Laudeman and Everett A Palmer. Quantitative measurement of observed workload in the analysis of aircrew performance. \textit{The International Journal of Aviation Psychology, 5}(2):187–197, 1995.
\item Erik Hollnagel. \textit{Human Reliability Analysis: Context and Control}. Academic press, 1993.
\item Esa M Rantanen. Measurement of temporal awareness in air traffic control. \textit{Proceedings of the Human Factors and Ergonomics Society Annual Meeting, 53}(1):6–10, 2009.
\item Kyle S Hilliard, Esa M Rantanen, Jamison R Heard, and Ernest Fokoué. Time pressure and task prioritization in a dynamic time-sharing environment. Presented at the \textit{Human Factors and Ergonomics Society 70th International Annual Meeting}, October 22 2026.
\item Brian R Levinthal and Esa M Rantanen. Measurement of taskload and performance in a dynamic multi-task experiment. In \textit{Proceedings of the Human Factors and Ergonomics Society Annual Meeting, 48}, pp. 567–570. SAGE Publications Sage CA: Los Angeles, CA, 2004.
\item Xidong Xu and Esa M Rantanen. Timing of discrete actions: Evidence for perceptual dominance in human performance. In \textit{Proceedings of the Human Factors and Ergonomics Society Annual Meeting, 47}, pp. 581–585. SAGE Publications, Sage CA: Los Angeles, CA, 2003.
\item Margaret A Gray, Zhuorui Yong, Abhijan Wasti, Esa M Rantanen, and Jamison R Heard. Measuring temporal awareness for human-aware AI. In \textit{Proceedings of the Human Factors and Ergonomics Society Annual Meeting, 67}, pp. 1817–1823. SAGE Publications, Sage CA: Los Angeles, CA, 2023.
\item J Raymond Comstock Jr and Ruth J Arnegard. \textit{The multi-attribute task battery for human operator workload and strategic behavior research}. Technical Report NASA-TM-104174, NASA Technical Memorandum, 1992.
\item Kyle S Hilliard, Calvin AR Nau, Esa M Rantanen, and Jamison R Heard. Examining temporal awareness through interpretable clustering. In \textit{Proceedings of the Human Factors and Ergonomics Society Annual Meeting, 70}, pp. 1239–1245. SAGE Publications, Sage CA: Los Angeles, CA.
\item Thomas O’Neill, Nathan McNeese, Amy Barron, and Beau Schelble. Human–autonomy teaming: A review and analysis of the empirical literature. \textit{Human Factors, 64}(5):904–938, 2022.
\item Nathan McNeese, Mustafa Demir, Nancy J Cooke, and Christopher Myers. Teaming with a synthetic teammate: Insights into human-autonomy teaming. \textit{Human Factors, 60}(2):262–273, 2018.
\item Thomas B Sheridan and W L Verplank. \textit{Human and computer control of undersea teleoperators}. Technical report, Massachusetts Institute of Technology Cambridge Man-Machine Systems Lab, 1978.
\item Mitchell Rogovin. \textit{Three Mile Island: A report to the commissioners and to the public. Volume II, Part 2}. Technical Report NUREG/CR-1250(Vol.2)(Pt.2), Nuclear Regulatory Commission, Washington, DC (United States). Three Mile Island Special Inquiry Group, 04 1979.
\item Jens Rasmussen. Skills, rules, and knowledge; signals, signs, and symbols, and other distinctions in human performance models. \textit{IEEE Transactions on Systems, Man and Cybernetics, (3)}:257–266, 1983.
\item Jens Rasmussen, A M Pejtersen, and L P Goodstein. \textit{Cognitive systems engineering}. Wiley, 1994.
\item Erik Hollnagel. \textit{Cognitive reliability and error analysis method (CREAM)}. Elsevier, 1998.
\item Erik Hollnagel and David D Woods. Cognitive systems engineering: New wine in new bottles. \textit{International Journal of Human-Computer Studies, 51}(2):339–356, 1983.
\item Ludwig von Bertalanffy. \textit{General System Theory: Foundations, Development, Applications}. Braziller, 1968.
\item Guy A Boy. Model-based human systems integration. In A. Madni et al., editor, \textit{Handbook of Model-Based Systems Engineering}, pp. 471–499. Springer, 2023.
\item Harry Heft. \textit{Ecological psychology in context: James Gibson, Roger Barker, and the legacy of William James’s radical empiricism}. Psychology Press, 2001.
\item James J Gibson. \textit{The senses considered as perceptual systems}. Houghton Mifflin, 1966.
\item Edwin Hutchins. \textit{Cognition in the Wild}. MIT Press, 1995.
\item Jiaje Zhang and Donald A Norman. Representations in distributed cognitive tasks. \textit{Cognitive Science, 18}(1):87–122, 1994.

\end{enumerate}


\end{document}